\documentclass[12pt,preprint]{aastex}
\usepackage{epsfig}
\usepackage{natbib}
\usepackage{graphicx}
\usepackage{slashbox}
\usepackage{multirow}
\usepackage{lscape}
\usepackage{mathrsfs,amssymb}
\usepackage{amsmath}
\usepackage{subfigure}
\usepackage{amssymb}
\usepackage{multirow}
\usepackage{tabularx}
\usepackage{rotating}
\usepackage{amsmath}
\usepackage{ulem}
\usepackage{lineno}

\newcommand       \cm           {\,{\rm cm}}

\newcommand       \eV           {\,{\rm eV}}
\newcommand       \keV           {\,{\rm keV}}
\newcommand       \g            {\,{\rm g}}
\newcommand       \K            {\,{\rm K}}

\newcommand       \s            {\,{\rm s}}

\newcommand       \NH           {N_{\rm H}}
\newcommand       \nH           {n_{\rm H}}
\newcommand       \simlt        {\lesssim}
\newcommand       \simgt        {\gtrsim}
\newcommand       \gtsim        {\gtrsim}

\newcommand       \mum          {\,{\rm \mu m}}
\newcommand       \ppm          {\,{\rm ppm}}

\newcommand       \simali       {\sim\,}

\newcommand       \rmH          {{\rm H}}

\newcommand       \Eprime      {E'}
\newcommand       \siinsic      {\left({\rm Si/H}\right)_{\rm SiC}}

\newcommand       \be           {\begin{equation}}
\newcommand       \ee           {\end{equation}}
\newcommand       \photon {\,{\rm photon}}
\newcommand       \photons {\,{\rm photons}}
\newcommand       \tauism {\tau_{\rm ISM}}
\newcommand       \tausic {\tau_{\rm SiC}}
\newcommand       \Fmod {F_{\rm mod}}
\newcommand       \fBIC {f_{\rm BIC}}
\countdef\decade=200
\advance\decade by \year
\countdef\hours=201
\advance\hours by \time
\divide\hours by 60
\countdef\mins=202
\advance\mins by \hours
\multiply\mins by 60
\multiply\hours by 100
\countdef\miltime=203
\advance\miltime by \hours
\advance\miltime by \time
\advance\miltime by -\mins

\shorttitle{X-ray Absorption Spectroscopy of SiC Dust}
\title{
\vspace*{-2.0em}
{\normalsize\rm Accepted for publication in
               {\it The Astrophysical Journal}}\\
\vspace*{1.0em}
Probing Interstellar Silicon Carbide Dust
through X-ray Absorption Spectroscopy.
I.~Model Spectra
\\{\small DRAFT: \today ~~}
}
\author{Linli~Yan\altaffilmark{1,2}
             and Aigen Li\altaffilmark{2}
             }
\altaffiltext{1}{School of Mathematics and Physics,
                       Anhui Jianzhu University, 
                       Hefei, Anhui 230601, China;
                       {\sf yan.linli@foxmail.com}}
\altaffiltext{2}{Department of Physics and Astronomy,
                        University of Missouri,
                        Columbia, MO 65211, USA;
                        {\sf lia@missouri.edu}}          

\begin{document}

\begin{abstract}
Silicon carbide (SiC) grains are known to condense
in the outflows of carbon-rich evolved stars,
as revealed by the detection in the circumstellar
envelopes of these stars of the 11.3$\mum$
emission or absorption feature characteristic of
the Si--C stretch. They are subsequently injected
into the interstellar medium (ISM) and 
are therefore expected to be a significant
constituent of interstellar dust.
Indeed, the presence of SiC grains in the ISM
is manifested through the identification of
presolar SiC grains of stellar origin
in primitive meteorites.
However, the 11.3$\mum$ absorption feature
of SiC has never been seen in the ISM.
While oxidative destruction of SiC
is often invoked, recent studies have shown that
the destruction rate of SiC dust through oxidation
is considerably smaller than the injection rate
from carbon stars.
As X-ray spectroscopy offers an alternative
diagnostic through element-specific absorption
edges that encode material-dependent fine structures,
here we explore the X-ray absorption and scattering
properties of SiC grains for various grain sizes and
for a canonical interstellar size distribution, 
utilizing the X-ray experimental data of SiC
of different crystal symmetries and local atomic
environments. We calculate the fine structures of
SiC grains near the K absorption edge of carbon 
and the K and L edges of silicon. These results
will facilitate the search for, identification and
quantification of interstellar SiC dust in future
high-resolution X-ray spectroscopic observations.
\end{abstract}


\section{Introduction}\label{sec:intro}
The bulk mass of interstellar dust is undoubtedly 
in amorphous silicates (Li \& Draine 2001a;
Kemper et al.\ 2004; Li et al.\ 2007;
Zeegers et al.\ 2019; Rogantini et al.\ 2019;
Psaradaki et al.\ 2023, 2026) 
and carbonaceous grains in the form
of graphite (Mathis et al.\ 1977, Draine \& Lee 1984,
Weingartner \& Draine 2001, Li \& Draine 2001b),
refractory organics (Li \& Greenberg 1997),
or hydrogenated amorphous carbon (Jones et al.\ 2013). 
Silicon carbide (SiC), a thermally robust and chemically
stable compound, is known to be also present
in the interstellar medium (ISM), as revealed by
the identification of presolar SiC grains
(through their isotopic anomalies)
in primitive meteorites, a class of meteorites that
essentially remain chemically unaltered
since their formation in the solar nebula
(e.g., see Lodders \& Amari 2005).
On the other hand, it has long been suggested 
that SiC grains could condense in the outflows
of carbon stars in which the carbon-to-oxygen
ratio exceeds unity \citep[e.g., see][]{Wildt1933,
Friedemann1969, Gilman1969, LoddersFegley1998,
FerrarottiGail2006,YasudaKozasa2012, Nanni2021}.
SiC grains in the circumstellar envelopes
around carbon stars have been detected through
the 11.3$\mum$ emission or absorption feature
characteristic of the Si--C stretch of SiC solids
(e.g., see Speck et al.\ 1997, Mutschke et al.\ 1999).
Following their condensation in carbon stars, SiC grains
will be driven out of the stellar atmospheres and injected
into the ISM by radiation pressure.
Therefore, it is natural to expect that SiC
would be a significant constituent of interstellar dust.
However, as elaborated below, the nondetection of
the characteristic 11.3$\mum$ feature of SiC
in the ISM puts this at odds (Whittet et al.\ 1990).

Nearly four decades ago, Whittet et al.\ (1990) searched
for the 11.3$\mum$ absorption band of SiC in the diffuse ISM
along the line of sight toward the Galactic center.
The lack of any spectral evidence for solid SiC led
Whittet et al.\ (1990) to place an upper limit on
the abundance of silicon relative to hydrogen (i.e., Si/H)
in SiC dust to be at most $\simali$5\% of that in silicate dust.
They speculated that SiC grains could be destroyed in the ISM
by oxidation. More recently, Chen et al.\  (2022) utilized
molecular dynamics simulations and performed
density functional theory calculations to investigate
the oxidation of SiC dust in the ISM.
It is found that, although the reaction of an oxygen
atom with a SiC molecule is exothermic and could
cause CO-loss, the destruction rate of SiC dust
through oxidation is considerably smaller than 
the currently believed stellar injection rate
(see Groenewegen et al.\ 1998, 2009;
Nanni et al.\ 2013, 2019,
Ventura et al.\ 2014, 2018).
Therefore, the lack of the 11.3$\mum$ absorption
feature of SiC dust in the ISM remains a mystery.

Although the infrared (IR) spectral properties of SiC dust
have been extensively investigated, its behavior
in the X-ray regime remains largely unexplored.
X-ray observations provide a powerful and
independent diagnostic of dust composition.
In particular, X-ray absorption fine structure (XAFS)
spectroscopy can reveal details about the chemical bonding,
crystal structure, and local atomic environment of solids
\citep{Lee2010, Zeegers2017, Costantini2019,
Rogantini2019, Psaradaki2020, Corrales2025}.
If SiC is a non-negligible component of interstellar dust, 
its characteristic absorption edges of carbon and silicon
atoms may show up in the X-ray spectra of bright
background X-ray sources. Indeed, observations
from XMM-Newton and Chandra have detected
additional absorption structures near the Si K-edge
that cannot be fully reproduced by conventional
silicate dust, suggesting the possible contribution
of other silicon-bearing materials such as SiC \citep{Zeegers2017}.
Developing accurate models of X-ray absorption
by SiC dust is therefore essential for interpreting
these features and for extending dust diagnostics
from the IR to the high-energy regime.

This study investigates the X-ray absorption and
scattering properties of SiC dust over a broad range
of grain sizes and polytypes, with particular attention
paid to the fine structures near the major absorption edges.
In \S\ref{sec:polytypes} we briefly discuss the polytypes
of SiC solids. We derive in \S\ref{sec:dielectric} the dielectric
functions (or refractive indices) of these SiC polytypes.
In \S\ref{sec:results} we calculate their X-ray
absorption and scattering properties
and discuss their size dependences
as well as their future detectabilities
in \S\ref{sec:discussion}. Finally, our major results
are summarized in \S\ref{sec:summary}.

\section{SiC Polytypes}\label{sec:polytypes}
SiC solids exhibit a variety of crystalline structures.
These polymorphs can be broadly classified into
cubic ($\beta$-SiC) and hexagonal or rhombohedral
($\alpha$-SiC) systems. 
Cubic $\beta$-SiC, also referred to as 3C-SiC,
has a zinc blende structure and represents 
the thermodynamically stable phase
at temperatures $T\simlt1800\K$.
In contrast, $\alpha$-SiC includes several polytypes
including 4H-SiC and 6H-SiC, which are structurally 
more complex and generally form under conditions
of higher temperatures ($T\simgt2000\K$).
These structural differences lead to variations
in bandgap width and electronic structure \citep{Choyke2004},
which in turn can produce subtle but detectable changes
in X-ray absorption features.

Presolar SiC grains found in meteorites are predominantly
$\beta$-SiC, and are believed to originate from carbon-rich
AGB stars \citep{Bernatowicz1987, Ming1989}.
Although there is currently no direct observational
evidence for the existence of $\alpha$-SiC in the ISM,
IR spectral analyses and laboratory comparisons
suggest that $\alpha$-SiC formation is possible
in the high-temperature and dynamic environments
of evolved stars \citep{Speck2005ApJ, Pitman2008}.
Therefore, in this work we will consider
both 6H-SiC ($\alpha$-SiC)
and 3C-SiC ($\beta$-SiC).

\section{Complex Refractive Indices
            of SiC Solids}\label{sec:dielectric}
The absorption and scattering behaviors of SiC dust in
the X-ray regime are governed by its energy-dependent
complex refractive indices,
expressed as $m(E) = n(E) + i k(E)$,
where $E$ denotes the photon energy.
Here, $k(E)$, the imaginary part of $m(E)$,
directly reflects the absorption strength of the material, 
while $n(E)$, the real part of $m(E)$, describes its effect
on the phase propagation of electromagnetic waves.
These two quantities are not independent,
but interrelated through the Kramers–Kronig relations:
\begin{equation}
n(E) = 1 + \frac{2}{\pi} \, \mathcal{P}
\int_0^{\infty} \frac{\Eprime\, k(\Eprime)}
{\Eprime^2 - E^2} \,d\Eprime ~~,
\label{eq:kk}
\end{equation}
where $\mathcal{P}$ indicates that the Cauchy
principal value is to be taken over the integral
(in order to avoid the singularity
at $\Eprime = E$),
and $\Eprime$ is the photon energy
integration variable \citep{Landau1960}.

It is clear from eq.\,\ref{eq:kk} that a reliable
determination of $k(E)$ across a wide energy
range is required to derive $n(E)$ and is essential
for accurately characterizing the X-ray absorption
and scattering properties of SiC dust.
Based on experimental measurements,
\cite{Henke1993} provided a broadband data set
of the complex refractive indices of SiC
in X-rays,\footnote{%
  https://henke.lbl.gov/optical\_constants/
  }
although they did not distinguish different crystal
polytypes and had limited spectral resolution
near the absorption edges.
\cite{Laor1993} constructed the complex refractive 
indices over a wide energy range for $\alpha$-SiC
based on earlier laboratory measurements and
astrophysical modeling. More recently, \cite{Liu2010}
measured the high-resolution X-ray absorption
near-edge structure (XANES) spectra
for 3C-SiC ($\beta$-SiC)
and 6H-SiC ($\alpha$-SiC),
revealing detailed fine structures
of the Si and C K edges.
In the near-edge region, the absorption
coefficient divided by the photon energy
is proportional to $k(E)$ \citep{Zeegers2017}.
This enables one to use the XANES data to 
refine the traditional refractive index datasets.

In this study, we first constructed $k(E)$ 
over a broad energy range for SiC
by combining the data sets of \citet{Henke1993},
\cite{Laor1993} and \citet{Liu2010}.
For energies below 20$\eV$, we adopted the $k(E)$
data from \citet{Laor1993}; 
above 30$\eV$, the data from \citet{Henke1993} were used,
except those near the C K and Si K edges 
where fine structures are present.
Around these absorption edges,
the high-resolution XANES spectra 
of \citet{Liu2010} were adopted, normalized
and adjusted in both offset and amplitude to
align with the overall energy-dependency trend
of $k(E)$ reported by \citet{Henke1993}.
Finally, the gap between 20 and 30$\eV$ was 
bridged using a smooth curve to ensure continuity.

\begin{figure*}[ht!]
\centering
\includegraphics[width=1.0\textwidth]{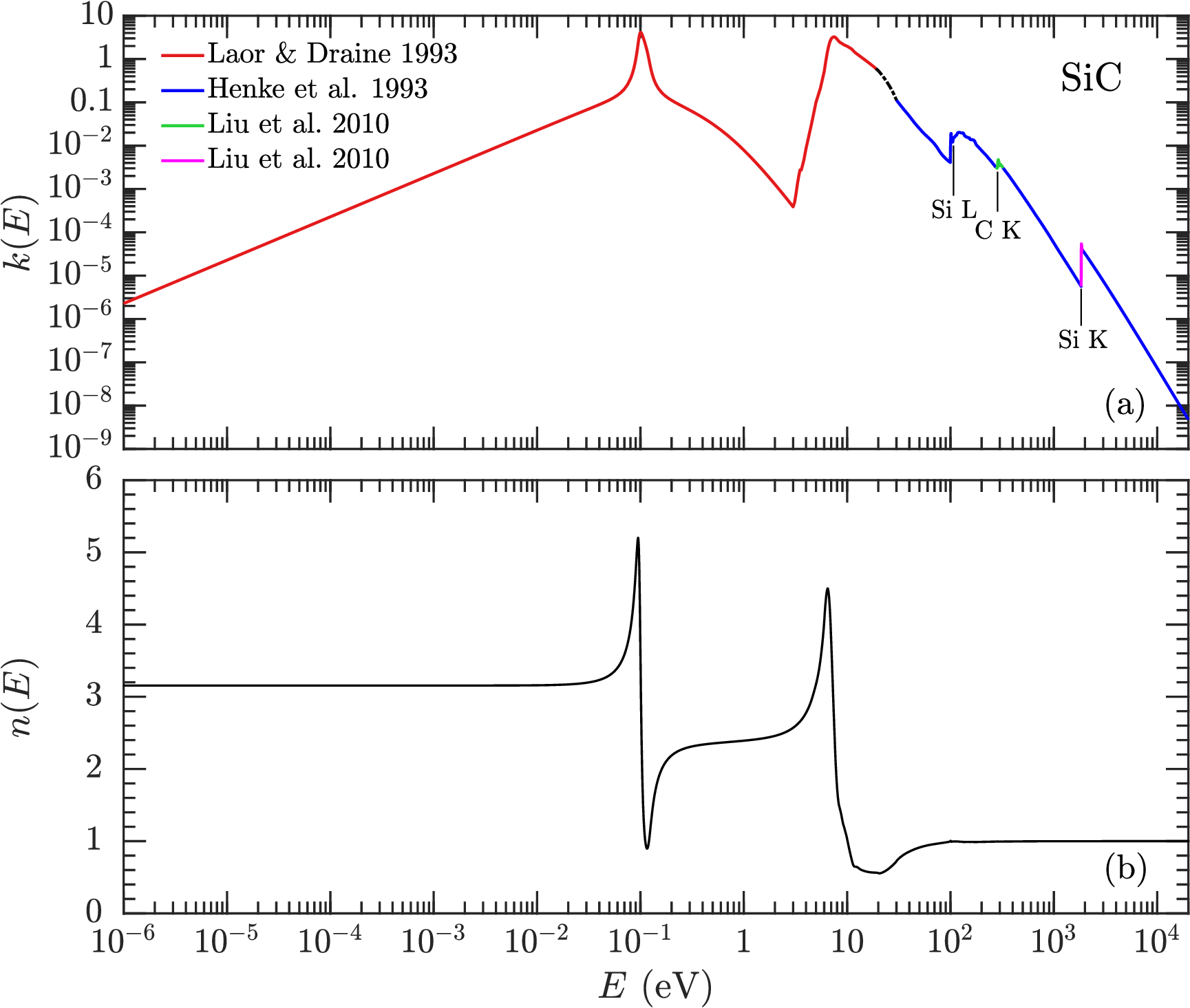}
\caption{%
The imaginary (upper panel)
and real (bottom panel) parts
of the complex refractive indices
of 6H-SiC ($\alpha$-SiC).
The imaginary parts are constructed
from \citet{Henke1993},
\cite{Laor1993} and \citet{Liu2010}.
The gap between 20 and 30$\eV$
is bridged as a smooth black dash-dotted line.
The real parts are calculated from the imaginary
parts, utilizing the Kramers-Kronig relations
(see eq.\,\ref{eq:kk}).
\label{fig:nk}
}
\end{figure*}

\begin{figure*}[ht!]
\centering
\includegraphics[width=1.0\textwidth]{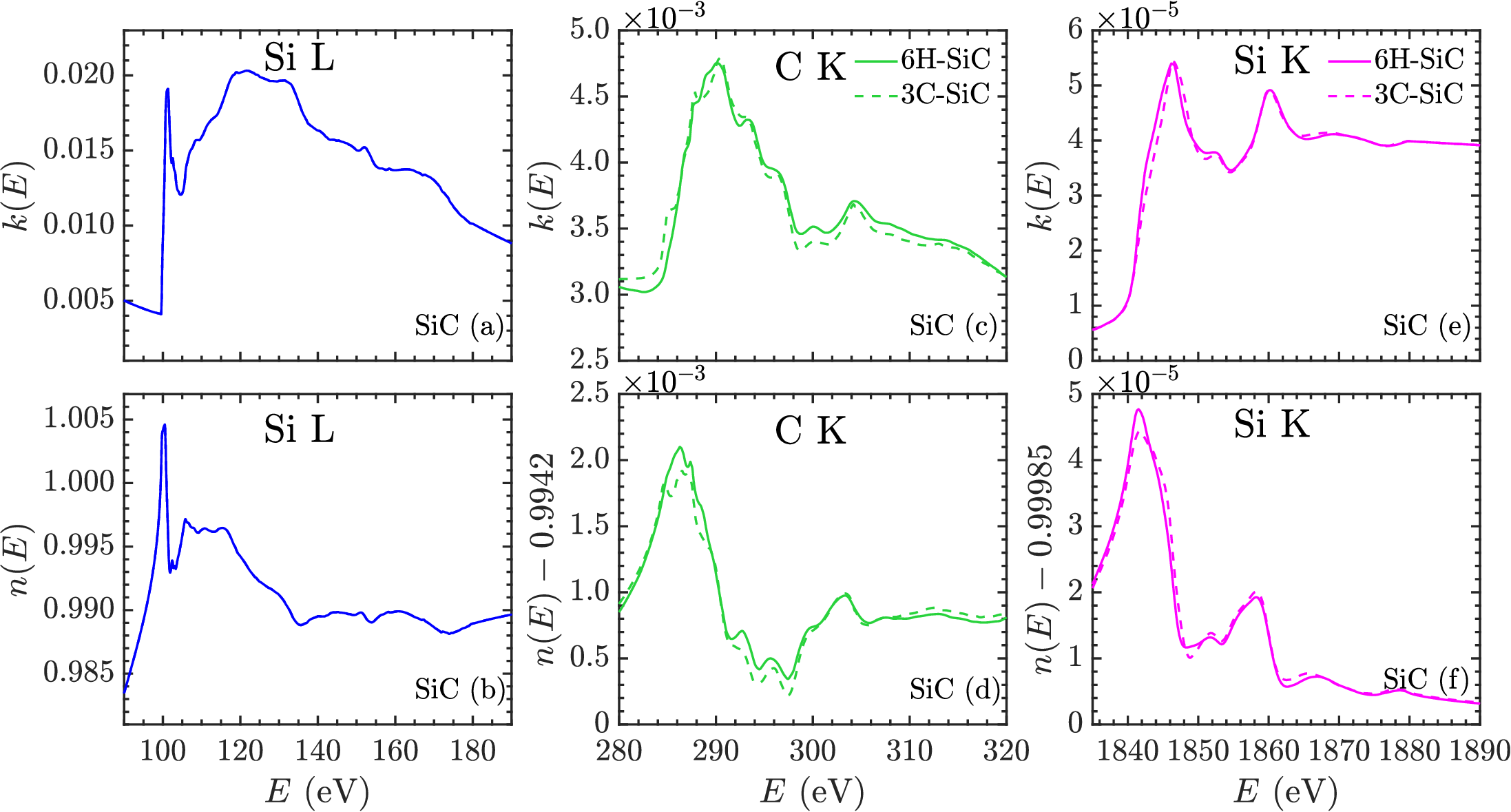}
\caption{%
The complex refractive indices
of 6H-SiC ($\alpha$-SiC),
and 3C-SiC ($\beta$-SiC)
around the absorption edges.
\label{fig:absedges}
}
\end{figure*}

Based on the constructed $k(E)$, we utilized
eq.\,\ref{eq:kk} to calculate $n(E)$,
thereby obtaining a set of high spectral
resolution complex refractive indices for SiC
that captures the absorption edge structure
in detail (see Figure~\ref{fig:nk}).
The prominent peak in the imaginary
part $k(E)$ at $\simali$0.1$\eV$ corresponds
to the Reststrahlen band of SiC,  which arises
from the strong lattice-vibrational resonances. 
At higher energies, the broad absorption band
around $\simali$7$\eV$ is mainly associated
with the electronic interband transitions,
where transitions involving valence-band states 
and higher-energy electronic states
become important.
The apparent dip at $\simali$3$\eV$ is
related to the construction of $k(E)$,
because the experimental data in this energy
range are limited. It is caused by joining
the experimental $k(E)$ data in the UV
to that in the IR (see Laor \& Draine 1993).
But this does not affect our results
since small $k(E)$ around 3$\eV$ does not
contribute much to $n(E)$ in the integration
of $k(E)$ over energy through
the Kramers-Kronig relation. 
Above 10$\eV$, the imaginary part $k(E)$
shows an overall decreasing trend with $E$,
due to the reduced photoelectric cross section
at higher photon energies, as X-rays become
less likely to be absorbed by bound electrons.
Superimposed on this trend,
as illustrated in Figure~\ref{fig:absedges},
sharp rises occur near the elemental absorption
edges such as the Si L-edge ($\simali$100$\eV$),
C K-edge ($\simali$285$\eV$),
and Si K-edge ($\simali$1845$\eV$),
corresponding to inner-shell excitations.
The corresponding dispersive behavior in $n(E)$
also shows characteristic structures near 
the absorption edges, although very weak,
and gradually approaches unity above 100$\eV$.
This is because $n(E)$  is derived from $k(E)$  
through the Kramers-Kronig relation (see eq.\,1), 
which involves an integration over the entire
energy range. Therefore, the sharp variations
of $k(E)$ near the absorption edges are
smoothed out in $n(E)$, 
resulting in relatively weak dispersive features.
After all, $k(E)$ at $E>100\eV$ is rather small
and thus its contribution to $n(E)$ in the integration
is small. As a result, $n(E)$ is nearly unity at $E>100\eV$.  
Since the complex refractive indices of 6H-SiC
and 3C-SiC differ only slightly near the absorption edges,
we will primarily present the results for 6H-SiC,
except where fine structures around the absorption edges 
are specifically discussed.

\section{Results}\label{sec:results}
Based on the calculated complex refractive indices 
presented in the previous section, we investigate 
the X-ray absorption and scattering properties of 
SiC grains over a broad range of grain sizes. 
The absorption features near the C and Si K-edges 
are mainly determined by inner-shell electronic
transitions and provide the characteristic signatures
of SiC grains. The grain-size dependence of
the X-ray scattering and absorption at energy
$E$ is governed by grain shape, composition
(through $n$ and $k$), and size
\citep{BohrenHuffman1983}.
We assume a spherical shape for SiC grains.

To accurately evaluate the absorption ($Q_{\rm abs}$)
and scattering ($Q_{\rm sca}$) efficiency factors
and the scattering asymmetry factor
$g\,\equiv \langle \cos{\theta} \rangle$ 
(where $\theta$ denotes the scattering angle)
of spherical SiC grains over a broad range of radii
($a$\,=\,0.001, 0.01, 0.1, 1, and 10$\mum$),
we make use of different computational techniques,
depending on the size parameter $x\equiv 2\pi a/\lambda$ 
and the complex refractive index,
where $\lambda$ is the wavelength. 
For $x < 0.001$, the electric dipole approximation
is applied, where the absorption dominates and
the scattering is negligible.
For size parameters approaching or exceeding unity,
scattering becomes anisotropic and exhibits a more 
complex energy dependence,
requiring more advanced computational techniques.
Therefore, for $0.001 < x < 5 \times 10^5$
and $|m| x \ < 5 \times 10^5$,
we adopt the Mie computational scheme
of \citet{Wang1991}.
For large grains with $x > 5 \times 10^5$
and $|m| x> 5 \times 10^5$, 
we adopt the geometric optics
approximation, with diffraction
and internal reflection included
\citep{BohrenHuffman1983, van_deHulst1957}.

\begin{figure*}[ht!]
\centering
\includegraphics[width=1.0\textwidth]{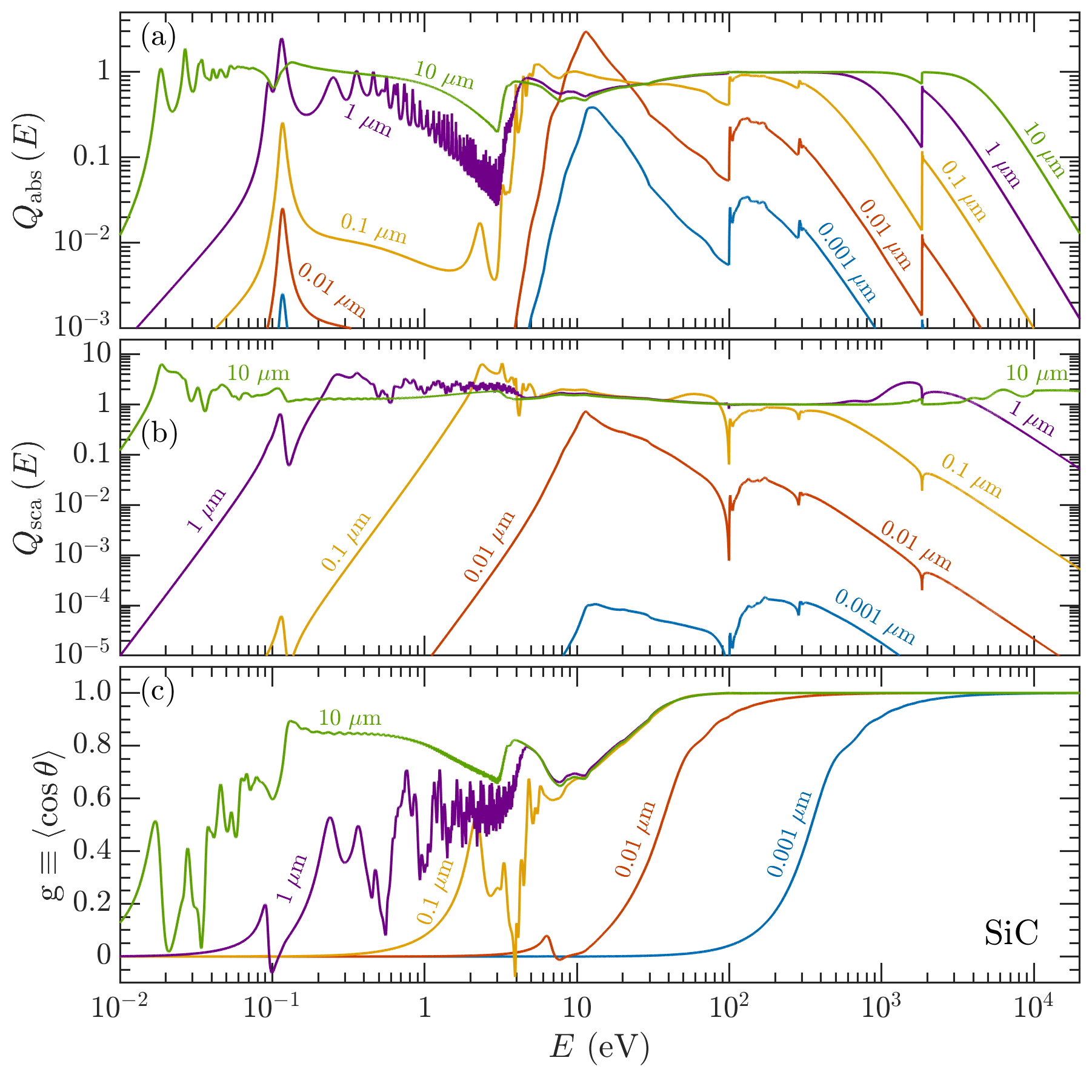}
\caption{%
Absorption and scattering efficiency factors,
as well as the scattering asymmetry factor
$g\,\equiv \langle \cos{\theta} \rangle$
(where $\theta$ is the scattering angle)
for spherical 6H-SiC grains of various radii.
Curves are labeled by grain radius $a$ (in $\mu$m).
\label{fig:qabs}}
\end{figure*}

As shown in Figure~\ref{fig:qabs}, the absorption
and scattering efficiency factors of spherical 6H-SiC
grains exhibit a strong dependence on grain size,
consistent with the general behavior expected 
from Mie theory \citep[e.g., see][]{Corrales2016}.
Here we focus on the SiC X-ray absorption and 
scattering properties resulting from the calculated 
complex refractive indices and their fine structures 
near the absorption edges.
As the grain radius increases, both absorption 
and scattering efficiencies rise with $E$
as long as $x\simlt 1$.
For very small grains with $a$\,=\,0.001 and 0.01$\mum$,
absorption dominates and scattering is much smaller
than absorption, as expected from the Rayleigh scattering.
For grains with $a\gtsim 0.1\mum$,
the scattering efficiency becomes comparable
to the absorption efficiency at $E > 10\eV$,
highlighting the importance of including
the scattering effects, particularly when modeling
the radiative transfer involving large grains.
At very high energies (e.g., $E\simgt1\keV$),
scattering becomes more important than absorption.
The prominence of the absorption-edge structures 
in both $Q_{\rm abs}$ and $Q_{\rm sca}$ decreases 
as the grain size increases.

As shown in Figure~\ref{fig:qabs}, 
the oscillatory structures are most evident
for grains of radii $a$\,=\,1$\mum$
at $E$\,$\simali$0.2--4$\eV$
and $a$\,=\,10$\mum$
at $E$\,$\simali$0.02--0.05$\eV$.
These oscillatory structures can be understood
in terms of elementary optics: they arise from
the destructive interference between the incident
and forward-scattered light.
The phase difference between a ray that traverses
a large spherical grain without deviation
(i.e., the forward-scattered ray)
and a ray that traverses the same physical path
outside the sphere is
$\Delta\phi\approx\left(2\pi/\lambda\right)
2 a \left[n(E)-1\right] = 2x \left[n(E)-1\right]$,
where $a$ is the grain radius and $n(E)$ is the real
part of the refractive index.
The two rays undergo alternating
constructive and destructive interferences,
giving rise to a series of oscillatory structures,
with the maxima of the oscillation amplitudes
occuring at $\Delta\phi = (2j+1)\pi$,
where $j$ is an integer,
with $j=0$ corresponding to
the principal destruction peak
(see Bohren \& Huffman 1983).
As $n$ varies with $E$,
the energies at which the oscillatory
structures peak,
$E$\,$\propto$\,$\left[a(n-1)\right]^{-1}$,
are not a simple scale of $a^{-1}$.
This explains why grains of $a$\,=\,0.01
and 0.001$\mum$ do not show
oscillatory structures at
$E$\,$\simali$20--50$\eV$
(for $a$\,=\,0.01$\mum$)
or $E$\,$\simali$200--500$\eV$
(for $a$\,=\,0.001$\mum$),
while grains of $a$\,=\,10$\mum$
show pronounced oscillations at
$E$\,$\simali$0.02--0.05$\eV$
(see Figure~\ref{fig:qabs}).
We note that the prominence of these
oscillatory structures also depends on $k(E)$,
the imaginary part of the index of refraction.
When $k(E)$ is small, a ray can propagate through
the grain and establish stable internal electromagnetic
modes. For large $k(E)$, a rapid attenuation of
the internal field would damp these modes and
suppress the oscillatory structures.

The scattering asymmetry factor
$g\,\equiv \langle \cos\theta \rangle$ also increases
with grain size, indicating enhanced forward scattering
and stronger directionality for larger grains.
Meanwhile, the energy dependence of both the absorption
and the scattering efficiency factors becomes 
progressively weaker with increasing size,
gradually approaching gray extinction.

To further assess the attenuation capability of SiC dust
on X-ray radiation, we calculate the optical depth
based on the computed absorption and scattering
efficiency factors. The optical depth quantifies
the cumulative reduction of radiation intensity
due to absorption and scattering as photons
propagate through a dusty medium. 
For spherical SiC grains of radii $a$,
the optical depth per unit hydrogen column 
density $\NH$ at photon energy $E$
is given by:
\begin{equation}
\frac{\tau_i(a, E)}{\NH} = \pi a^2 Q_i(a, E) 
\left\{ 
\frac{\left({\rm Si/H}\right)_{\rm SiC}\,\mu_{\rm SiC}\,m_{\rmH}}
{\left(4\pi/3\right) a^3 \rho_{\rm SiC}}
\right\} ~~,
\quad i = \mathrm{abs},\, \mathrm{sca},\, \mathrm{ext},
\label{eq:tau}
\end{equation}
where $Q_{i}(a,E)$ represents the absorption, scattering
or extinction efficiency factor of a spherical SiC grain
of radius $a$ at energy $E$,
with $Q_{\rm ext}(a,E) = Q_{\rm abs}(a,E) + Q_{\rm sca}(a,E)$,
$\left({\rm Si/H}\right)_{\rm SiC}$ is the Si/H abundance,
i.e., the number of Si atoms (relative to H)
locked up in SiC dust, 
$\mu_{\rm SiC}\approx40$ is the molecular weight
of SiC, $m_{\rmH}\approx1.67 \times 10^{-24}\g$
is the mass of a hydrogen atom,
and $\rho_{\rm SiC}\approx 3.22\g\cm^{-3}$
is the mass density of solid SiC materials.
%

\begin{figure*}[ht!]
\centering
\includegraphics[width=1.0\textwidth]{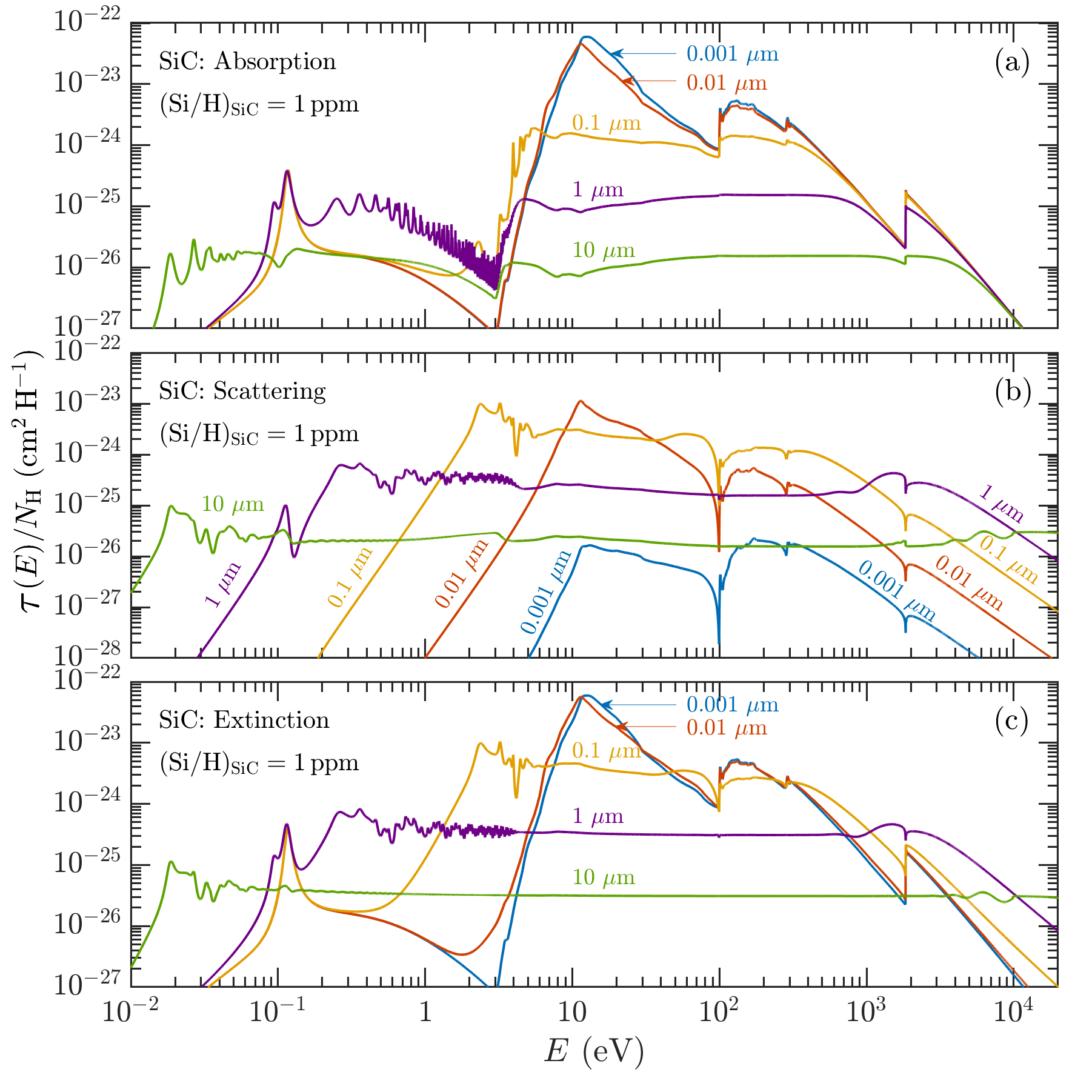}
\caption{%
Absorption, scattering, and extinction
optical depths per hydrogen column ($\NH$)
for spherical 6H-SiC grains with different radii.
Each curve is labeled by grain radius $a$ (in $\mu$m)
and locks up $\left({\rm Si/H}\right)_{\rm SiC}=1\ppm$
in SiC dust.
\label{fig:tau}}
\end{figure*}

As shown in Figure~\ref{fig:tau}, the optical depth
of SiC dust---including absorption, scattering,
and extinction---just like the efficiency factors
$Q_{\rm abs}$, $Q_{\rm sca}$, and $Q_{\rm ext}$,
exhibits strong dependence on grain size.
One exception is that, for very small grains
($a\simlt0.01\mum$), the absorption optical depth
$\tau_{\rm abs}$ shows little dependence on grain size,
as expected from the Rayleigh approximation
(see Bohren \& Huffman 1983). 
For the smallest grains considered here
(i.e., $a$\,=\, 0.001 and 0.01$\mum$),
a bump appears in the absorption optical depth
at $\simali$10$\eV$.
This bump is associated with the energy-dependent
optical response of SiC in the UV.
The imaginary part of the refractive index
exhibits a pronounced enhancement
around 7$\eV$, the absorption efficiency
depends on both the real and imaginary parts
of the complex refractive index,
whose combined effects give rise to
the absorption feature around 10$\eV$.
Similar features are also present
in the scattering optical depths.
As the grain size increases, $\tau_{\rm abs}$ gradually decreases
and becomes nearly flat for $a \gtsim 1\mum$,
exhibiting a ``gray absorption'' behavior.
At high photon energies ($E \gtrsim 2\keV$), 
$\tau_{\rm abs}$ rapidly decreases and converges
across different grain sizes, indicating that the absorption
is dominated by the total number of atoms
rather than the grain size.

In contrast, the scattering optical depth
$\tau_{\rm sca}$ is much more sensitive
to grain size. For a given $\siinsic$,
$\tau_{\rm sca}$ increases with grain size
provided $a\simlt0.1\mum$.
When grains reach $a\simgt1\mum$, 
$\tau_{\rm sca}$ decreases as the grain size increases.
For these large grains ($a\simgt1\mum$),
at high energies $\tau_{\rm sca}$ varies little with $E$.

The combination of absorption and scattering
leads to the extinction optical depth $\tau_{\rm ext}$.
For very small grains, $\tau_{\rm ext}$ is dominated by
absorption, with little contribution from scattering
(e.g., for $a = 0.001\mum$, $\tau_{\rm sca}$  is lower
than $\tau_{\rm abs}$ by $\simali$ 3–-4 orders of magnitude).
For $a\simgt0.01\mum$, $\tau_{\rm sca}$  becomes comparable
to $\tau_{\rm abs}$ at $E > 1\eV$. Apparently, scattering needs
to be included in radiative transfer calculations. 
Once the grain size exceeds $10\mum$, 
$\tau_{\rm ext}$ becomes essentially independent
of $E$, entering the gray extinction regime.

Figure~\ref{fig:tau} also clearly shows that
the Si K, L, and C K absorption edges are more
pronounced in small grains with $a\simlt0.01\mum$.
For grains with $a\simgt1\mum$, none of the Si L, K
and C K edges show up in the X-ray extinction profiles
of SiC dust. Even for $a=0.1\mum$, the Si L and C K edges
are weak. Apparently, the Si L, K and C K edges are diagnostics
of SiC grain size.

\begin{figure*}[ht!]
\centering
\includegraphics[width=1.0\textwidth]{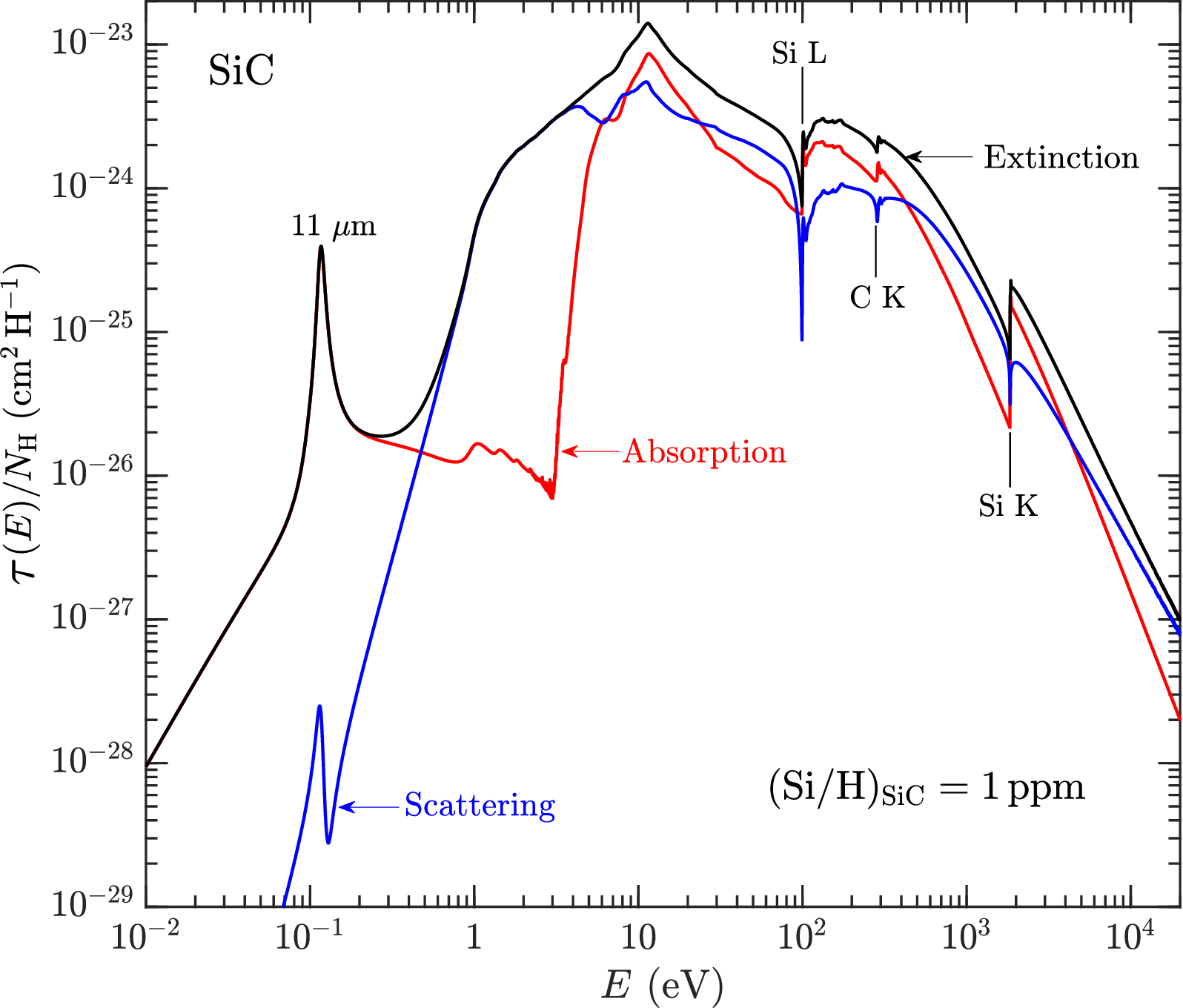}
\caption{
Size-averaged absorption, scattering, and extinction
optical depths per $N_{\mathrm{H}}$ for 6H-SiC grains
obtained by integrating over the MRN size distribution. 
\label{fig:tau2}}
\end{figure*}

We note that interstellar dust grains are not composed of
a single size, but instead follow a certain size distribution.
To realistically characterize the overall attenuation behavior
caused by a population of SiC grains spanning multiple sizes
in radiative transfer, we adopt the classical MRN power-law
size distribution \citep{Mathis1977} to compute the size-averaged
optical depth spectra of SiC dust. This allows a more accurate
description of the extinction under realistic interstellar
conditions. The MRN size distribution assumes that the differential
number density of grains within the size range
$a_{\min} < a < a_{\max}$ follows a power law:
\begin{equation}
\frac{\mathrm{d}n}{\mathrm{d}a} = A_{\rm SiC}\,n_{\mathrm{H}}\, a^{-3.5} ~~,
\label{eq:MRN}
\end{equation}
where $\mathrm{d}n$ is the number density of SiC grains
in the size interval between $a$ and $a+\mathrm{d}a$,
$n_{\mathrm{H}}$ is the number density of hydrogen, 
$a_{\min} = 0.005\mum$ is the lower size cutoff,
and $a_{\max} = 0.25\mum$ is the upper size cutoff.
The normalization constant $A_{\rm SiC}$ is determined
by the amount of Si atoms depleted in SiC grains:
\begin{equation}
A_{\rm SiC} =
\frac{\siinsic\,\mu_{\rm SiC}\, m_{\rm H}}
{\int_{a_{\min}}^{a_{\max}}
\left(4\pi/3\right)\rho_{\rm SiC}
a^{-0.5}\,\mathrm{d}a}~~.
\label{eq:Asic}
\end{equation}
With this size distribution, the size-averaged optical depth
per hydrogen column at energy $E$ can be expressed as:
\begin{equation}
\frac{\tau_i(E)}{\NH} =
\int_{a_{\min}}^{a_{\max}}
\frac{1}{\nH}\,
\frac{\mathrm{d}n}{\mathrm{d}a}\,
\pi a^2 Q_i(a, E)\,
\mathrm{d}a,
\quad i = \mathrm{abs},\, \mathrm{sca},\, \mathrm{ext} ~~.
\label{eq:tau2}
\end{equation}

Figure~\ref{fig:tau2} shows the size-averaged
absorption, scattering and extinction optical depths
obtained by integrating over the MRN size distribution. 
At low energies ($E < 0.2$ eV), 
the interaction of photons with SiC is
dominated by lattice vibrational modes 
associated with the ionic component of the crystal, 
resulting in absorption-dominated attenuation
with negligible contributions from scattering.
A prominent absorption peak appears at 10.63$\mum$,
corresponding to the Si--C stretching mode characteristic
of SiC. In the intermediate energy range ($0.2< E < 5\eV$), 
scattering is the dominant contributor to the extinction.
This is because, at these intermediate energies,
the imaginary part of the refractive index, $k$, 
is rather small (see Figure~\ref{fig:nk})
and therefore scattering becomes more important
than absorption. As $k(E)$ reaches its local minimum
at $E$\,$\simali$3$\eV$, one sees a pronounced
depression in the absorption optical depth near 3$\eV$. 
However, as the extinction is dominated by scattering,
this depression is absent in the extinction optical depth.
At higher energies ($5< E < 4000\eV$), absorption and
scattering contribute comparably.
However, scattering becomes dominant again
at $E>4000\eV$, and the extinction decreases rapidly
with increasing energy.

\begin{figure*}[ht!]
\centering
\includegraphics[scale=0.45]{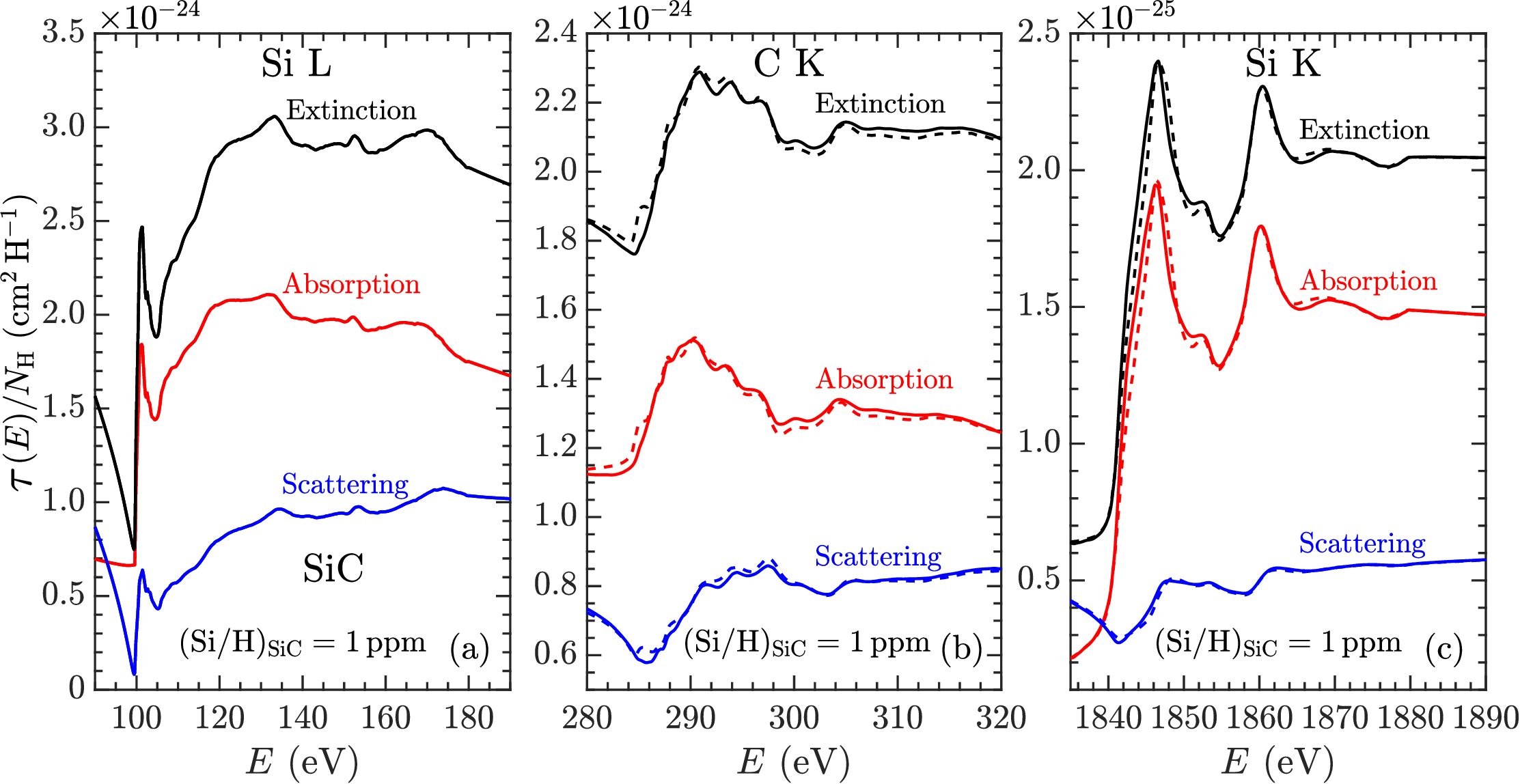}
\caption{
Size-averaged absorption, scattering, and extinction
optical depths per $N_{\mathrm{H}}$ near the Si L, C K,
and Si K absorption edges, obtained by integrating over
the MRN size distribution.
Solid lines are for 6H-SiC and dashed lines are for 3C-SiC,
illustrating the fine-structure differences
between the two SiC polytypes.
\label{fig:edges}}
\end{figure*}

The Si L, K and C K edges are also pronounced
in the size-integrated optical depth profiles.
As zoomed in Figure~\ref{fig:edges},
the optical depth rapidly rises when approaching
each absorption edge and subsequently exhibits
oscillatory variations due to XAFS
(e.g., the Si K edge shows
a ``bunny-ear''-like profile,
with its two ``ears'' peaking
at $\simali$1845$\eV$ and
$\simali$1860$\eV$, respectively).
The absorption remains the dominant contributor
to the total attenuation; 
however, scattering is not negligible,
contributing approximately 30\%, 40\%, and 25\%
to the extinction near the Si L, C K, and Si K edges,
respectively. 

\section{Discussion}\label{sec:discussion}
\subsection{Can X-ray spectroscopy
                    reveal large, $\mu$m-sized
                    SiC grains?}\label{sec:xray_ir}
As mentioned in \S\ref{sec:intro},
SiC is one of the major condensates
formed in carbon-rich AGB stars 
and has been identified as presolar grains
in primitive meteorites. 
However, despite its well-established
circumstellar origin, convincing evidence
for SiC in the diffuse ISM remains elusive. 
Previous searches for interstellar SiC have
mostly relied on the characteristic Si--C
stretching feature at $\simali$11.3$\mum$, 
which has not been convincingly detected in
the Galactic diffuse ISM. 
This non-detection is interpreted
as evidence that SiC represents
only a minor fraction of the interstellar
silicon (see Whittet et al.\ 1990).
Another possibility is that SiC grains
may exist in a size regime where their IR
signatures become weak and difficult to detect.

To investigate the effects of grain sizes
on the detectability of SiC in the ISM, 
we calculate the absorption, scattering,
and extinction cross sections
per unit volume ($V$),
i.e., $C_{\rm abs}/V$, $C_{\rm sca}/V$, and 
$C_{\rm ext}/V$, around the Si--C vibrational
feature at $\simali$11.3$\mum$
and the Si K-edge for spherical, $\mu$m-sized
SiC grains of different radii.
For a spherical grain of radius $a$,
$C_i/V=3Q_i/4a$, where
$i$ refers to abs, sca, and ext,
$C_i=\pi a^2 Q_i$ is the corresponding
cross section, and $V=4\pi a^3/3$ is the grain volume.

\begin{figure*}[ht!]
\centering
\subfigure{\includegraphics[width=0.45\textwidth]{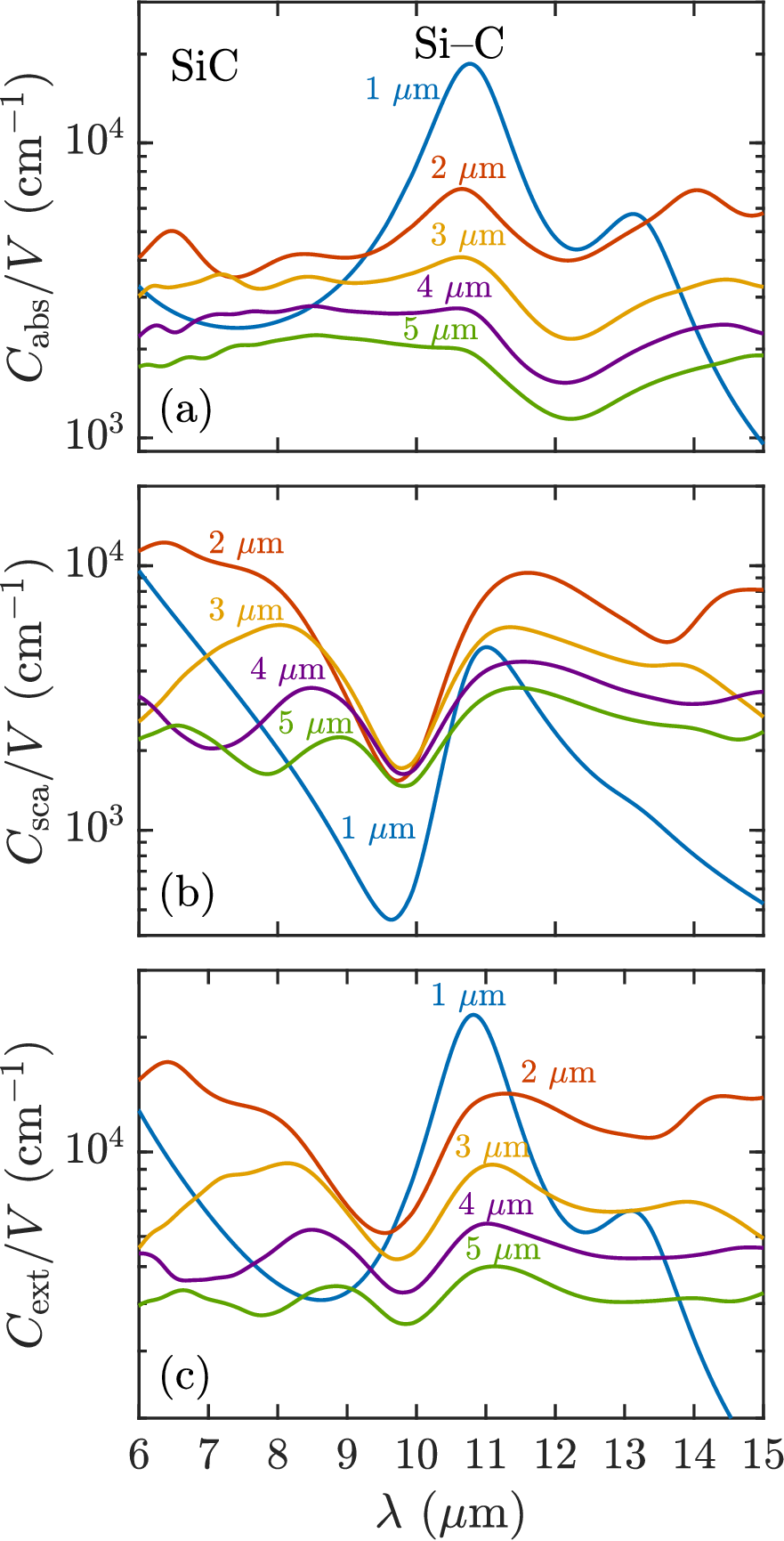}}
\hspace{0.01\textwidth}
\subfigure{\includegraphics[width=0.43\textwidth]{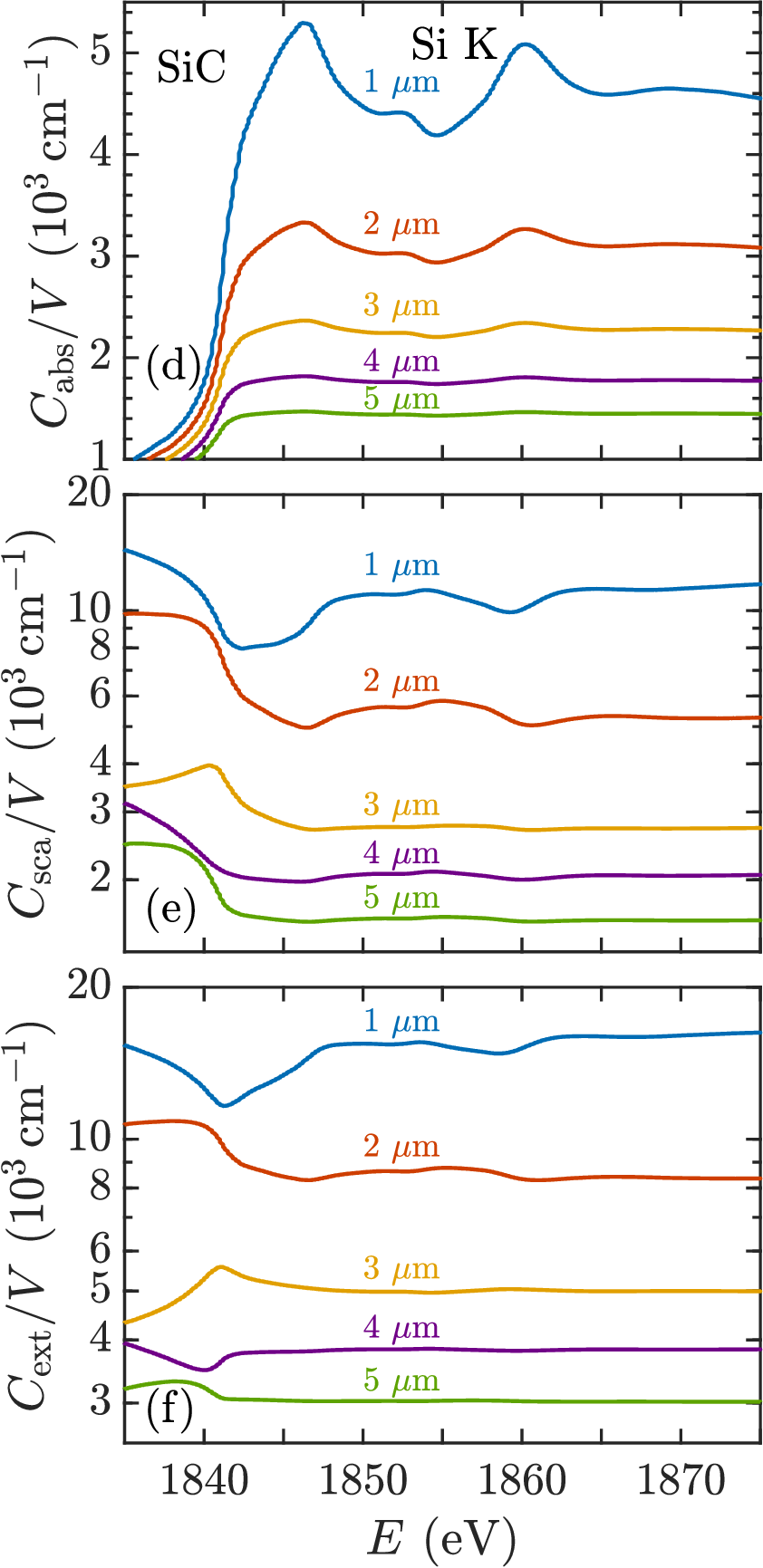}} 
\caption{
Grain size dependences of the absorption, scattering, 
and extinction cross sections per unit volume of SiC grains.
Panels (a)--(c) show $C_{\rm abs}/V$, $C_{\rm sca}/V$,
and $C_{\rm ext}/V$, respectively, 
around the Si--C vibrational feature at $\simali$11.3$\mum$.
Panels (d)--(f) present the corresponding cross sections
near the Si K edge. Different colors denote spherical SiC
grains with different radii.
\label{fig:Si-CvsSiK}}
\end{figure*}

As shown in Figure~\ref{fig:Si-CvsSiK}(a)--(c),
the 11.3$\mum$ feature of $\mu$m-sized
SiC grains weakens significantly
as grain size increases.
This supports the earlier suggestion
that large, $\mu$m-sized SiC grains
may be present in the diffuse ISM 
and escape detection (see Whittet et al.\ 1990).
We further examine whether the X-ray absorption
near the Si K-edge could potentially provide
a more effective probe of large, $\mu$m-sized
SiC grains if they are present in the diffuse ISM.
It is found that, 
although the Si K edge originates from
the atomic-scale photoelectric absorption
rather than the lattice vibrational modes,
as shown in Figure~\ref{fig:Si-CvsSiK}(d)--(f), 
$C_{\rm abs}/V$, $C_{\rm sca}/V$,
and $C_{\rm ext}/V$ also decrease
if the grain size is increased.
As a matter of fact, the Si K edge
is essentially unnoticeable even
for grains of $a$\,=\,1$\mum$.
Therefore, {\it if} interstellar SiC grains
are indeed predominantly $\mu$m-sized,
they would escape detection through X-ray
spectroscopy, just like the 11.3$\mum$ feature.
%

Experimentally, Amari et al.\ (1994)
found that, by number, 
$\simali$20\% of all the presolar SiC grains
in the size range of $\simali$0.2--6$\mum$
seen in the Murchison meteorite is in the fractions
greater than 1$\mum$ and only about 4\%
in the fraction less than 0.3$\mum$,\footnote{%
    By extracting presolar SiC grains from
    the Murchison meteorite through acid dissolution,
    Amari et al.\ (1994) studied the size distribution
    of presolar SiC grains and found that the size
    distribution has a maximum at 0.4$\mum$,
    and follows a power law with an exponent
    between $-4$ and $-5$ for sizes between
    0.7 and 3.2$\mum$.
    Taking an exponent of $-4.5$ and assuming
    that such an exponent extends to 6$\mum$,
    we estimate that large grains in the size range
    of 2--6$\mum$ account for $\simali$16\%
    of the total mass of those presolar SiC grains
    measured by Amari et al.\ (1994)
    in the size range of 0.2--6$\mum$.
    This estimate, however,
    is likely skewed toward larger sizes because
    the acid-extraction of smaller grains is expected
    to be less efficient.
   }
However, based on NanoSIMS measurements
of the Murchison meteorite
with a resolution of $\simali$50\,nm,
Hoppe et al.\ (2010) found
that submicron-sized SiC grains
are much more abundant than their larger,
micron-sized counterparts,
with those submicron-sized grains
representing most of the mass of presolar
SiC grains, e.g., $\simali$75\% in Murchison.
Theoretical calculations of SiC condensation
in evolved stars also point to a size distribution
peaking at $\simali$0.2--0.3$\mum$ or smaller,
depending on the stellar metallicity
(see Nanni et al.\ 2013, Ventura et al.\ 2014)
or the vibration temperature of
SiC clusters (see Yasuda \& Kozasa 2012), 
consistent with that of presolar SiC grains
found in meteorites (see Cristallo et al.\ 2020).
%

\subsection{X-ray detectability of interstellar SiC
                    grains with NewAthena}\label{sec:Athena}
NewAthena is a next-generation X-ray observatory
developed by the European Space Agency (ESA) to
explore the hot and energetic universe. 
Covering the energy range of $\simali$0.2--12$\keV$, 
NewAthena combines a large effective area of
$\simali$0.60\,m$^2$ at $E$\,=\,1$\keV$ 
with the high-resolution X-ray spectroscopy capability
of the X-ray Integral Field Unit (X-IFU),
which delivers an energy resolution of 
$\simali$2.5$\eV$ at $E$\,$<$\,7$\keV$.
These capabilities will enable precise measurements
of weak spectral features associated with XAFS, 
making NewAthena particularly well suited
for probing the composition and structure
of interstellar dust \citep{Barret2018, Cruise2025}.

To investigate whether the XAFS associated with 
interstellar SiC grains can be detected with future
high-resolution X-ray observations, we perform
spectral simulations using the response of
the NewAthena X-IFU.
The Si L edge ($\simali$0.10$\keV$) lies below
the low energy limit of the X-IFU ($\simali$0.2$\keV$)
and is therefore inaccessible to NewAthena. 
The C K edge at $\simali$0.29$\keV$ is affected
by the declining instrumental response toward
the low energy end of the X-IFU bandpass.
Consequently, these low energy absorption features
are difficult to detect with NewAthena.
In contrast, the Si K edge at $\simali$1.85$\keV$
lies in an energy range where the X-IFU achieves
high throughput and excellent spectral resolution, 
making it an ideal
diagnostic feature for identifying interstellar SiC dust
with NewAthena. Moreover, the characteristic separations
between the major structures around the Si K edge
are of the order of tens of eV, substantially larger than
the $\simali$2.5$\eV$ energy resolution of the X-IFU,
indicating that these fine structures
can be spectroscopically resolved by NewAthena.

We simulate NewAthena X-IFU ``observations''
using the publicly available instrument response
files.\footnote{%
The simulations employ the NewAthena X-IFU
redistribution matrix file
(RMF; \texttt{new\_athena\_xifu\_mar\_v2\_4eV\_gaussian.rmf})
and ancillary response file
(ARF; \texttt{new\_athena\_xifu\_mar\_v2\_no\_filter.arf}),
available at
\url{https://x-ifu.irap.omp.eu/en/resources/for-the-community}.
}
The simulations are performed within the {\tt XSPEC}
spectral fitting package (version 12.15.1; \citealt{Arnaud1996}).
The intrinsic X-ray spectrum of a background
X-ray source is assumed to be a power-law:
\begin{equation}
F_S(E) = \left(\frac{E}{{\rm keV}}\right)^{-\Gamma}
\photons\s^{-1}\keV^{-1}\cm^{-2}  ~~,
\end{equation}    
where the photon index is set to be $\Gamma=2$,
and the normalization is set to be 
$F_S(E=1\keV) =1\photon\s^{-1}\keV^{-1}\cm^{-2}$.
This choice corresponds to a representative,
moderately bright X-ray source and provides
sufficient photon statistics for evaluating
the detectability of weak absorption features. 

We assume that the X-ray signals from the background
source pass through an interstellar cloud of gas and dust
as well as SiC dust. We take the hydrogen column density
of the cloud to be $\NH=1\times10^{22}\cm^{-2}$.
The interstellar X-ray extinction per H column,
$\tauism/\NH$, is calculated from
the \texttt{TBabs} model of \citet{Wilms2000}.
The amount of silicon (relative to H) locked up in SiC grains
is taken to be $({\rm Si/H})_{\rm SiC}$\,=\,1--5$\ppm$.
The X-ray extinction of SiC dust per H column,
$\tausic/\NH$, is calculated from eq.\,\ref{eq:tau2}
for a MRN-type size distribution and a silicon abundance
of $({\rm Si/H})_{\rm SiC}$ in SiC dust.
Therefore, the X-ray spectrum of the background source
``seen'' by NewAthena---we call it the ``data''---will be:
\begin{equation}\label{eq:source}
F_{\rm data}(E) = F_S(E)\,\exp
\left\{-\NH\left(\frac{\tauism}{\NH}
+\frac{\tausic}{\NH}\right)\right\} ~~.
\end{equation}    

\begin{figure*}[ht!]
\centering
\includegraphics[scale=0.45]{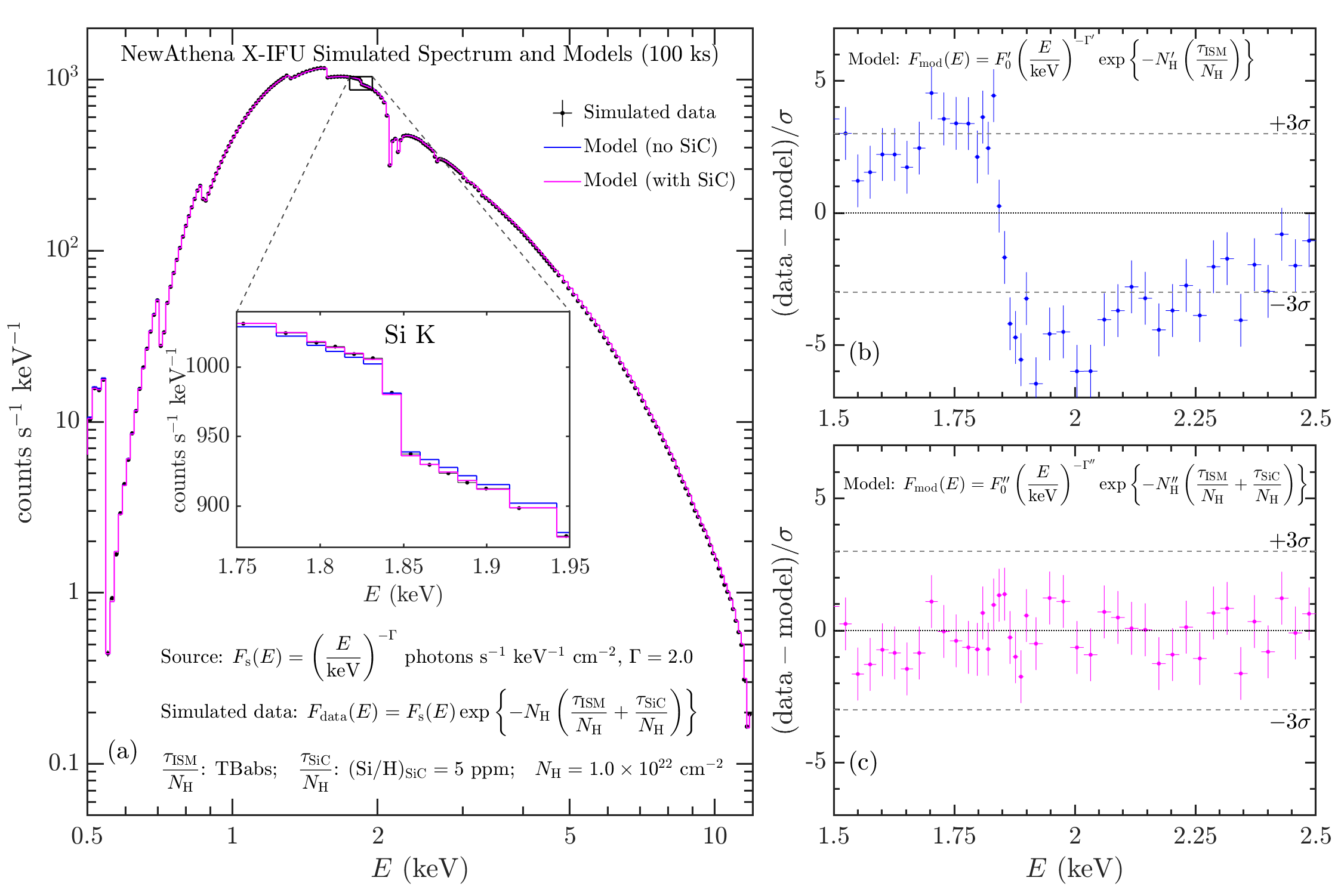}
\caption{
Simulated NewAthena X-IFU spectrum
in comparison with model spectra (a) 
as well as fitting residuals (b, c). 
Panel (a) shows the simulated spectrum
(``data''; black line with data points) 
together with the best-fit spectra obtained
from models with (magenta line)
or without SiC grains (blue line).
The inserted panel zooms in
on the Si K-edge structure. 
Panels (b) and (c) show the fitting residuals 
in the 1.5–-2.5$\keV$ energy range, 
obtained by fitting the simulated spectrum
with models without SiC grains (b) 
or with SiC grains of
$\left({\rm Si/H}\right)_{\rm SiC}=5\ppm$ (c). 
Here, $\sigma$ denotes the statistical
uncertainty of the simulated data.
}
\label{fig:simulation}
\end{figure*}

To investigate the dependence of the detectability
on photon statistics, simulations are performed
on NewAthena with exposure times of 10\,ks and 100\,ks.
To avoid excessive over-sampling and to improve
the statistical quality of the spectra,
the simulated spectra are re-grouped
from 19,488 channels into 227 energy bins
according to the instrumental resolution.
For illustration, we show in Figure~\ref{fig:simulation}a
a simulated 100\,ks spectrum that would
be seen by NewAthena
with $\left({\rm Si/H}\right)_{\rm SiC}=5\ppm$.

Spectral fitting is performed over the 0.5--12\,keV
energy range using the re-grouped spectra.
%
For each simulated spectrum, we fit it in terms of
two models,\footnote{%
  Each model assumes a power-law background
  X-ray source with an unknown flux
  (i.e., $F_0^{\prime}$, $F_0^{\prime\prime}$)
  and an unknown power index
  (i.e., $\Gamma^{\prime}$, $\Gamma^{\prime\prime}$)
  attenuated by an interstellar cloud of gas
  and dust of an unknown H column
  (i.e., $\NH^{\prime}$, $\NH^{\prime\prime}$).
  By fitting the ``data'', we will determine
  $F_0^{\prime}$, $\Gamma^{\prime}$,
  and $\NH^{\prime}$ for the model without SiC,  
  and $F_0^{\prime\prime}$,
  $\Gamma^{\prime\prime}$,
  $\NH^{\prime\prime}$,
  and $\left({\rm Si/H}\right)_{\rm SiC}$
  for the model with SiC.
  }
one without SiC dust
(see eq.\,\ref{eq:mod_nosic}),
and one with SiC dust
but for which the Si/H depletion
$\left({\rm Si/H}\right)_{\rm SiC}$
is unknown (see eq.\,\ref{eq:mod_sic}):
\begin{equation}\label{eq:mod_nosic}
\Fmod(E) = F_0^{\prime}\,\left(\frac{E}{{\rm keV}}
\right)^{-\Gamma^{\prime}}\,\exp\left\{
-\NH^{\prime}\left(\frac{\tauism}{\NH}\right)\right\} ~~,
\end{equation}    
\begin{equation}\label{eq:mod_sic}
\Fmod(E) = F_0^{\prime\prime}\,\left(\frac{E}{{\rm keV}}
\right)^{-\Gamma^{\prime\prime}}\,\exp\left\{
-\NH^{\prime\prime}\left(\frac{\tauism}{\NH}
  +\frac{\tausic}{\NH}\right)\right\} ~~,
\end{equation}    
where $F_0^{\prime}$
(in unit of $\photons\s^{-1}\keV^{-1}\cm^{-2}$),
$\Gamma^{\prime}$, and $\NH^{\prime}$,
as well as $F_0^{\prime\prime}$
(in unit of $\photons\s^{-1}\keV^{-1}\cm^{-2}$),
$\Gamma^{\prime\prime}$,
and $\NH^{\prime\prime}$ are fitting parameters. 
Again, the interstellar X-ray extinction
$\tauism/\NH$ is given by the \texttt{TBabs} model
of \citet{Wilms2000}.
The X-ray extinction of SiC dust
$\tausic/\NH$ is calculated from eq.\,\ref{eq:tau2}
with varying silicon depletion
$({\rm Si/H})_{\rm SiC}$.

The best-fit spectra obtained from models
with or without SiC grains incorporated are also
shown in Figure~\ref{fig:simulation}a.
While both models closely reproduce
the ``data'' (i.e., the simulated spectrum),
a close inspection of the Si K edge reveals
that the model without SiC grains predicts
a somewhat higher flux than the ``data''.
In contrast, the model with SiC grains
perfectly fits the ``data'' in the Si K edge.
Nevertheless, the {\it spectral profiles}
for models with or without SiC grains
are very similar. Particularly, the Si K edge 
of the SiC-included model spectrum
shown in Figure~\ref{fig:simulation}a
does not exhibit a ``bunny-ear''-like profile.
Such a profile, seen in Figure~\ref{fig:edges}c,
is considerably weakened
when the dust-attenuated ``source''
spectrum (see eq.\,\ref{eq:source})
is folded with the energy-dependent
X-IFU instrumental efficiency and
effective area of NewAthena.
%
In contrast, the spectral differences
between models with and without SiC grains
can be better revealed by the model-fit residuals.
To evaluate whether the SiC component
is statistically required by the data,
we thus rely on the differences
in the fitting statistics
between these two models.
As shown in Figure~\ref{fig:simulation}b,c,
when the spectrum is fitted with the model
without SiC, significant systematic residuals
appear around the Si K absorption edge. 
In contrast, the model including a component
of SiC dust with $\left({\rm Si/H}\right)_{\rm SiC}=5\ppm$
successfully reproduces the Si K absorption edge,
demonstrating that SiC dust, if present with
an abundance of $\left({\rm Si/H}\right)_{\rm SiC}=5\ppm$,
could be robustly detected with a 100\,ks NewAthena 
X-IFU observation.

\begin{figure*}[ht!]
\centering
\includegraphics[scale=0.5]{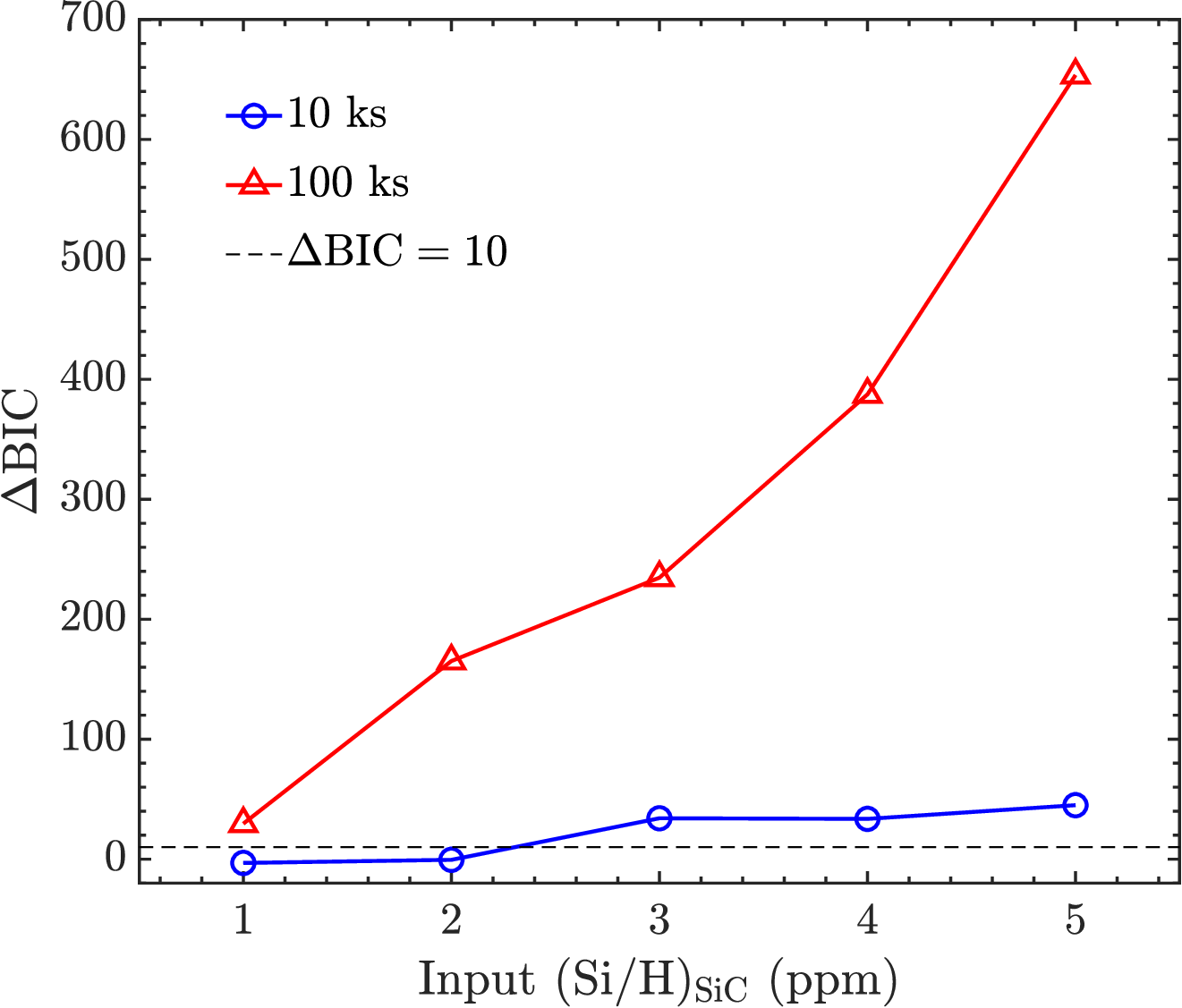}
\caption{
The Bayesian Information Criterion
difference, 
$\Delta{\rm BIC}=\fBIC({\rm noSiC})-\fBIC({\rm SiC})$,
obtained from fitting the NewAthena X-IFU
simulated spectra as a function of
$\left({\rm Si/H}\right)_{\rm SiC}$,
the input Si/H abundance, 
for exposure times of 10\,ks (blue line)
and 100\,ks (red line).
The dashed horizontal line plots
$\Delta$BIC\,=\,10, a common criterion
for favoring the model with a smaller $\fBIC$.
}
\label{fig:dbic}
\end{figure*}

To further quantify the statistical significance
of the detection of SiC dust, we calculate
the Bayesian Information Criterion
(BIC; \citealt{Schwarz1978}) for both models.
The BIC is defined as $\fBIC=-2\ln L+k\ln n$,
where $L$ is the maximum likelihood,
$k$ is the number of free parameters, 
and $n$ is the number of data points.
For spectra fitted with the $\chi^2$ statistics,
this expression can be written as
$\fBIC=\chi^2+k\ln n$, where $k$ again
is the number of free parameters, 
and $n$ is the number of spectral bins
included in the fitting. 
Let $\Delta{\rm BIC}$ be 
the BIC difference, defined as 
$\Delta{\rm BIC}=\fBIC({\rm noSiC})-\fBIC({\rm SiC})$.
Generally speaking, with $|\Delta{\rm BIC}|>10$,
the model with a smaller $\fBIC$
is more favorable \citep{kass1995}.
Figure~\ref{fig:dbic} shows the BIC difference
$\Delta{\rm BIC}$ as a function of exposure time
and $\left({\rm Si/H}\right)_{\rm SiC}$,
the Si/H depletion in SiC dust.
It is seen that, under the simulated NewAthena X-IFU
observing conditions, an exposure of 10\,ks
is sufficient to detect interstellar SiC grains
if they are present with
$\left({\rm Si/H}\right)_{\rm SiC}\gtsim3\ppm$,
while an exposure of 100\,ks can extend
the detection limit to approximately
$\left({\rm Si/H}\right)_{\rm SiC}\gtsim1\ppm$.
These simulations demonstrate that future
high-resolution X-ray spectroscopy
with NewAthena has the potential to
provide direct observational constraints
on the presence of SiC grains in the ISM.
As the Si K edge extinction profiles of
6H-SiC and 3C-SiC only differ by 
$\simali$10\% (see Figure~\ref{fig:tau2}c),
it is difficult for NewAthena spectroscopy
to distinguish these two polytypes.

Finally, it is worth noting that in realistic
interstellar environments, the Si K edge absorption
is not solely produced by SiC grains. Other Si-bearing
dust components, particularly amorphous silicates
and SiO$_2$, can contribute significantly to the X-ray
absorption structure. Therefore, the identification of
interstellar SiC in astronomical spectra requires
a comprehensive modeling of all major Si-bearing
dust components and a reliable separation of their
contributions. To achieve this, one requires an accurate
knowledge of the structural and compositional properties
of interstellar silicate materials: are they mainly pyroxene
(Mg$_x$Fe$_{(1-x)}$SiO$_3$) or mainly olivine
(Mg$_{2x}$Fe$_{2(1-x)}$ SiO$_4$) or a mixture?
what are their iron contents (i.e., what is $x$)?
what are the morphological structures of
interstellar silicate grains? are they compact
or porous? are they separated from carbon grains
or form composite grains together with carbon grains?
One also requires an accurate laboratory knowledge
of the near-edge structures of the refractive indices
of these aforementioned Si-bearing materials.
A full address of these issues is out of
the scope of the current work. 
The major goal of the current work
is to show what the SiC signal
can be expected to look like.

\section{Summary}\label{sec:summary}
We have utilized the experimental data to construct
the complex refractive indices of 6H-SiC and 3C-SiC
and calculate their absorption, scattering
and extinction properties for various grain sizes
over a broad energy range, from the IR to X-rays.
We have also calculated the size-averaged
X-ray absorption, scattering and extinction
optical depths by integrating over the canonical
MRN power law size distribution.
Most prominent in the optical depths
are the Si L-edge at $\simali$100$\eV$,
C K-edge at $\simali$285$\eV$, and 
Si K-edge at $\simali$1845$\eV$.
Subtle differences between
the fine structures of 6H-SiC and 3C-SiC
are attributed to variations in crystal symmetry
and local atomic coordination, which modify
the electronic density of states. 
The Si K edge extinction profiles of 6H-SiC
and 3C-SiC differ by only $\simali$10\%, 
making it difficult to distinguish these two
polytypes under current observational conditions.

We further examine the grain-size dependence 
of the IR and X-ray signatures of large,
$\mu$m-sized SiC grains.
The weakening of both the $11.3\mum$ Si--C 
vibrational feature and the Si K-edge structures 
for $\mu$m-sized SiC grains suggests that neither
IR spectroscopy nor X-ray spectroscopy is an effective
probe of interstellar SiC grains, if they are predominantly
$\mu$m-sized.

By simulating NewAthena X-IFU ``observations'',
we demonstrate that the Si K edge extinction feature
of interstellar SiC grains is potentially detectable
with future high-resolution X-ray spectroscopy,
if they follow the interstellar dust size distribution
and if their contributions to the X-ray absorption
structure can be separated from that of other
Si-bearing dust components,
particularly amorphous silicates.
With NewAthena X-IFU, SiC dust with
$\left({\rm Si/H}\right)_{\rm SiC}\gtsim3\ppm$
and $\gtsim1\ppm$ can be detected with
exposure times of 10\,ks and 100\,ks, respectively.
These results provide a quantitative assessment
of the detectability of interstellar SiC dust
and offer a theoretical basis for future
X-ray searches for this dust component.

\begin{acknowledgments}
We thank the anonymous referees for
constructive and insightful comments,
which have significantly improved
the presentation and quality of this work.
We thank Lijia Liu, Mingyu Ge and Wentao Ye
for helpful discussions and suggestions.
This work was supported by
the National Natural Science Foundation of China
(No.\,12473022), CMS-CSST-2021-A09, 
and the Talent Program of
the Anhui Provincial Department of Education
(No. 2024AH030011).

\end{acknowledgments}

\end{document}